\documentclass[12pt,letterpaper]{article}
\usepackage[T1]{fontenc}
\usepackage{lmodern,microtype}
\usepackage[margin=1in]{geometry}
\usepackage{amsfonts,amssymb,amsthm,mathtools}
\usepackage{graphicx,booktabs,tabularx}
\usepackage[numbers,sort&compress]{natbib}
\usepackage[hidelinks]{hyperref}
\title{Computer-assisted Morse indices of nonmagnetic Ginzburg--Landau vortices of degrees four through eight}
\author{Davis Rens\\
Independent researcher, Berkeley, California, USA\\
\href{mailto:davisrens@gmail.com}{davisrens@gmail.com}\\
ORCID: \href{https://orcid.org/0000-0001-5839-5197}{0000-0001-5839-5197}}
\date{}
\theoremstyle{plain}
\newtheorem{theorem}{Theorem}
\newtheorem{lemma}[theorem]{Lemma}
\newtheorem{proposition}[theorem]{Proposition}

\theoremstyle{remark}
\newtheorem{remark}[theorem]{Remark}
\newcommand{\R}{\mathbb R}
\newcommand{\C}{\mathbb C}
\newcommand{\ind}{\operatorname{ind}}
\newcommand{\Span}{\operatorname{span}}
\newcommand{\dd}{\,\mathrm d}
\newcommand{\E}{\mathcal E}
\begin{document}
\maketitle
\begin{abstract}
Multiply wound vortices are symmetric states whose stability is measured by the negative directions of the Ginzburg--Landau energy's second variation. We determine, conditional on explicit analytic inputs, the full real Morse indices of the standard planar nonmagnetic vortices of degrees four through eight: 12, 20, 30, 36 and 48. These attain the proposed bound $n(n-1)$ at degrees four through six and fall below it at degrees seven and eight; the latter does not refute the upper-bound conjecture. At degree four we also prove bounded-kernel nondegeneracy under the stated hypotheses; no kernel nondegeneracy claim is made at degrees five through eight. Exact-rational profile barriers and matching variational bounds certify the channel counts. A separately written FLINT verifier checks the finite arithmetic; Lean checks selected degree-four algebra and only part of the higher-degree development. The analytic hypotheses and written variational bridge remain explicit parts of the conditional conclusions.
\end{abstract}


\section{Introduction}\label{sec:intro}
Vortices are the basic winding defects in superconductivity theory. Abrikosov lattices provide the familiar collective setting, while rotationally symmetric vortices of higher degree are natural mathematical states that may lower their energy by breaking symmetry, including through splitting into simpler vortices. The present paper studies the nonmagnetic Ginzburg--Landau model, not a material sample or a full magnetic lattice. Its stability question is precise: how many independent real perturbation directions make the energy decrease to second order?

That number is the Morse index of the linearized energy. A positive index shows instability, but its size records more than the yes-or-no answer: it counts the independent negative directions in the full-plane problem. Phase rotation and translation supply symmetry zero modes; they are not counted as negative directions. Let $n$ denote the vortex degree. Angular Fourier decomposition separates the perturbation problem by mode number $m$. Each mode leads to a radial problem, which can couple two radial components.

The degree-one stability theory is classical. Mironescu proved positivity of the second variation~\cite{Mironescu1995}; Pacard and Rivi\`ere developed the linear theory~\cite[Chapter~3]{PacardRiviere2000}, and del Pino, Felmer and Kowalczyk proved a Hardy-type inequality~\cite{DPFK2004}. Ovchinnikov and Sigal established instability at higher nonmagnetic degrees~\cite{OvchinnikovSigal1997}. Gustafson and Sigal studied stability in the related magnetic model~\cite{GustafsonSigal2000}. Del Pino, Liu, Musso, Wei and Yang proved bounded-kernel nondegeneracy and real indices two and six at degrees two and three~\cite{DPLMWY2026}. They identified an admissibility step requiring further justification in Beaulieu's earlier general-degree nondegeneracy argument~\cite{Beaulieu2020}. We do not adjudicate that earlier argument.

Del Pino et al.\ conjectured that the nonmagnetic Morse index is bounded above by $n(n-1)$ at every degree~\cite[after Theorem~1.2]{DPLMWY2026}. Subject to the hypotheses below, our values extend the observed saturation and then show its failure: $36<42$ and $48<56$. This does not refute the upper-bound conjecture. Chen, Liu, Wei and Yang obtained reflection-space indices three and four at degrees eight and nine in constructing a nonradial solution at one of those degrees~\cite{CLWY2026}. Their restricted indices are distinct from the full real indices computed here. Our radial count three at $n=8$, $m=8$ is consistent with their reflection-space count in Proposition~5.1.

The main result is deliberately conditional. At degree four we use the general-degree analytic results stated in Appendix~\ref{sec:dependencies}; for degrees five through eight we state the needed profile, Fourier, form-domain and comparison inputs in Appendix~\ref{sec:hd-inputs}. Figure~\ref{fig:indices}~(top) compares the certified indices with the proposed bound, and Figure~\ref{fig:indices}~(bottom) shows where each radial negative direction occurs.

The proof follows a checkable chain rather than a floating-point eigenvalue calculation. Exact-rational barriers enclose the profile globally; finite lower witnesses and upper form bounds then meet in every relevant angular channel. A code-independent FLINT implementation checks the finite arithmetic. Lean verifies selected algebraic and certificate components, not the analytic passage from the finite matrices to the full-plane operator. The detailed certificates and variational arguments are collected in Appendices~\ref{sec:dependencies}--\ref{sec:computer}; Section~\ref{sec:proof-roadmap} explains how the bounds fit together.
\begin{figure}[!ht]
\centering
\includegraphics[width=.70\linewidth]{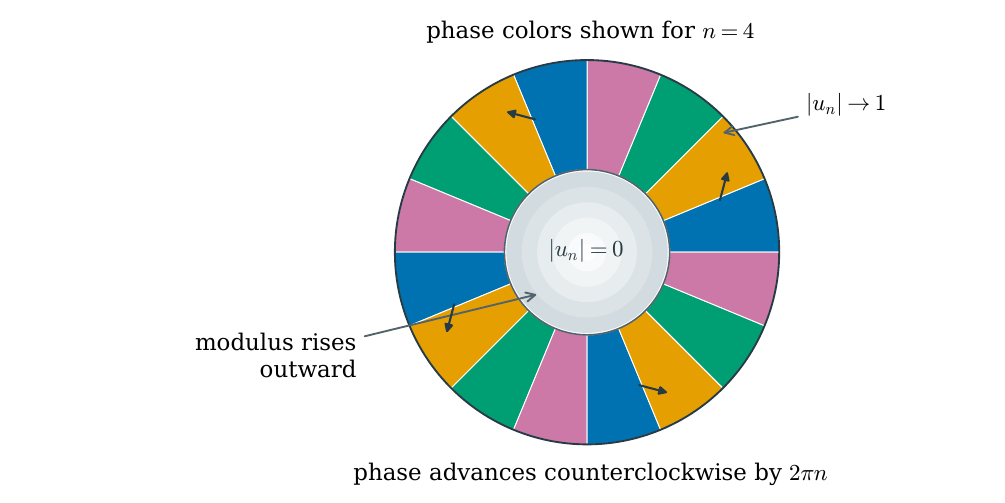}
\caption{Conceptual schematic of a degree-$n$ vortex, based on the ansatz $u_n=f_ne^{in\theta}$ and the boundary conditions in Appendix~\ref{app:model}, Eq.~\eqref{eq:profile}. The color sectors encode phase winding and the labels mark the zero-modulus core and unit-modulus far field; the drawing is not to scale and is an illustration, not measured or certified profile data.}
\label{fig:vortex}
\end{figure}

\section{Setting and main results}\label{sec:setting}
\begin{figure}[!ht]
\centering
\includegraphics[width=.70\linewidth]{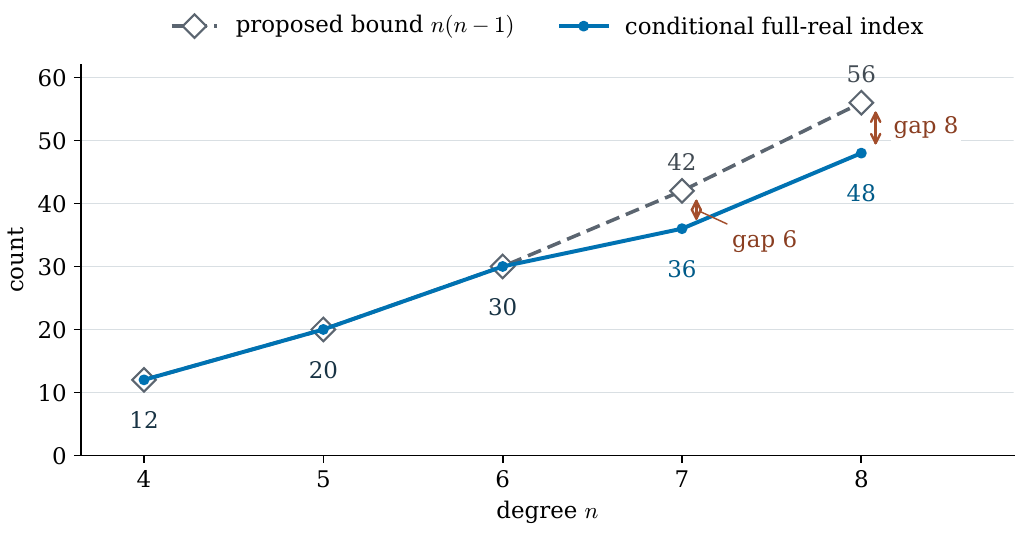}\par\smallskip
\includegraphics[width=.70\linewidth]{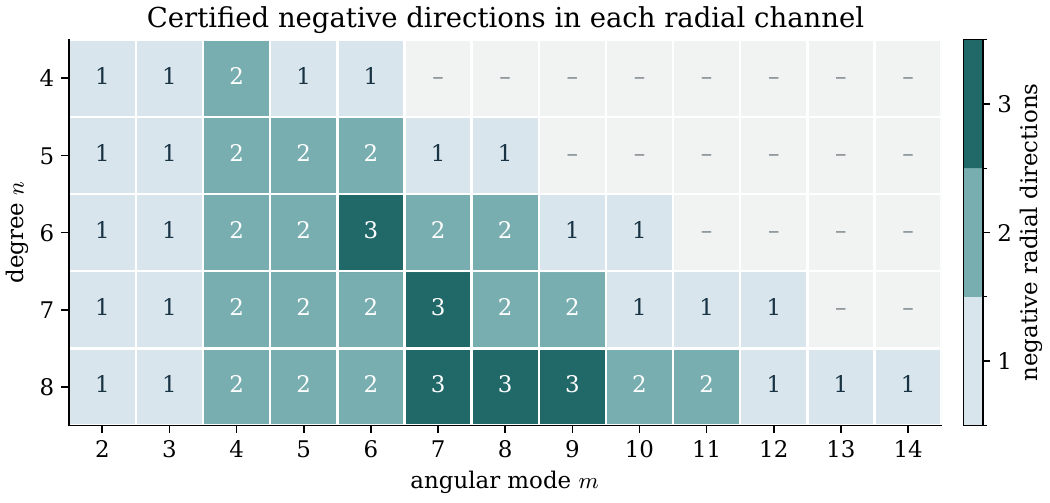}
\caption{Certified spectral summary for degrees four through eight: (top) conditional full-real Morse indices (filled circles) and the proposed upper bound $n(n-1)$ (open diamonds); at degrees four through six the values coincide, with the open diamond surrounding the filled index circle, while the shortfalls at degrees seven and eight are six and eight; (bottom) certified negative-direction counts in each intermediate radial channel, with angular mode increasing from left to right. Each radial count has two real angular copies; dashes mark modes outside the certified range, handled by analytic nonnegativity identities. Both panels use \texttt{data/morse-indices.json}, supported by \texttt{certificates/lower\_tests\_n4.json} and \texttt{degrees5-8/certificates/lower\_n*.json} in the archived supplement (DOI: 10.5281/zenodo.24326105). These are conditional mathematical quantities, not measured eigenvalues.}
\label{fig:indices}
\end{figure}

The standard degree-$n$ vortex has a circularly symmetric modulus and a phase that winds $n$ times (Figure~\ref{fig:vortex}); its equation and linearized energy are stated in Appendix~\ref{app:model}. In plain language, the index counts the independent infinitesimal ways the vortex can lower the energy. Under the hypotheses of the theorems below, the full real indices are 12, 20, 30, 36 and 48 for degrees four through eight, respectively. Table~\ref{tab:summary} compares these indices with the proposed bound $n(n-1)$: equality holds through degree six, with shortfalls of six and eight at degrees seven and eight. Figure~\ref{fig:indices}~(bottom) shows the radial counts by angular channel; each listed radial channel has two real angular copies, while modes outside this finite range are handled by the nonnegativity identities in Appendices~\ref{sec:dependencies}--\ref{sec:computer}.

\begin{table}[ht]
\centering
\caption{Results at a glance. The scope column summarizes, but does not replace, the hypotheses in Theorems~\ref{thm:main} and~\ref{thm:high}; the full-plane conclusions are conditional. Radial channel counts are shown in Figure~\ref{fig:indices}~(bottom).}\label{tab:summary}
\small\setlength{\tabcolsep}{4pt}
\begin{tabularx}{\linewidth}{@{}c c c c X l@{}}\toprule
$n$&Real index&$n(n-1)$&Relation&Scope&Proved in\\\midrule
4&12&12&Equal&Conditional on Appendix~\ref{sec:dependencies} inputs&Appendix~\ref{sec:assembly}\\
5&20&20&Equal&Conditional on Appendix~\ref{sec:hd-inputs} inputs&Appendix~\ref{sec:hd-upper}\\
6&30&30&Equal&Conditional on Appendix~\ref{sec:hd-inputs} inputs&Appendix~\ref{sec:hd-upper}\\
7&36&42&6 below&Conditional on Appendix~\ref{sec:hd-inputs} inputs&Appendix~\ref{sec:hd-upper}\\
8&48&56&8 below&Conditional on Appendix~\ref{sec:hd-inputs} inputs&Appendix~\ref{sec:hd-upper}\\
\bottomrule
\end{tabularx}
 \end{table}

\newpage
\begin{theorem}[Conditional, computer-assisted; degree four]\label{thm:main}
Using the general-degree analytic results of~\cite{DPLMWY2026} specified in Appendix~\ref{sec:dependencies}, the vortex $u_4=f_4e^{4i\theta}$ satisfies
\begin{align}
\ker_{C^2(\R^2;\C)\cap L^\infty}\mathcal L_4
 &=\Span_{\R}\{iu_4,\partial_{x_1}u_4,\partial_{x_2}u_4\},\label{eq:boundedkernel}\\
\ker_{L^2}\mathcal L_4&=\{0\},\qquad \ind_{\R}\mathcal L_4=12.\label{eq:index}
\end{align}
For the radial blocks defined in~\eqref{eq:block},
\begin{equation}\label{eq:counts}
(\ind Q_2,\ind Q_3,\ind Q_4,\ind Q_5,\ind Q_6)=(1,1,2,1,1),
\qquad \ker_{L^2}Q_m=\{0\}\ (2\le m\le6).
\end{equation}
\end{theorem}
The central block is the first case in this sequence requiring two negative directions. We give every channel its own certificates rather than relying on a reflection shortcut.

\begin{theorem}[Conditional, computer-assisted; degrees five to eight]\label{thm:high}
Assume the standard-profile, Fourier/form-domain and comparison inputs listed in Appendix~\ref{sec:hd-inputs}. Accepting the finite certificates through the exact verifier and the variational arguments of Appendices~\ref{sec:hd-barriers}--\ref{sec:hd-upper},
\[
 \ind(u_5)=20,\qquad \ind(u_6)=30,\qquad
 \ind(u_7)=36,\qquad \ind(u_8)=48.
\]
\end{theorem}

\begin{remark}[Scope and hypotheses]
Here ``certified'' means acceptance of finite exact-rational checks, not an unconditional formal theorem. Theorem~\ref{thm:main} uses the general-degree inputs of Appendix~\ref{sec:dependencies}. Theorem~\ref{thm:high} uses the four inputs of Appendix~\ref{sec:hd-inputs} and the variational bridge in Appendix~\ref{sec:hd-upper}. The bridge is argued in the text and is not formalised in Lean. Lemma~\ref{lem:hd-remainder} proves the profile remainder needed by both theorems; their remaining spectral and form-domain hypotheses are separate.
\end{remark}
\section{How the proof works}\label{sec:proof-roadmap}
\begin{figure}[!ht]
\centering
\includegraphics[width=.94\linewidth]{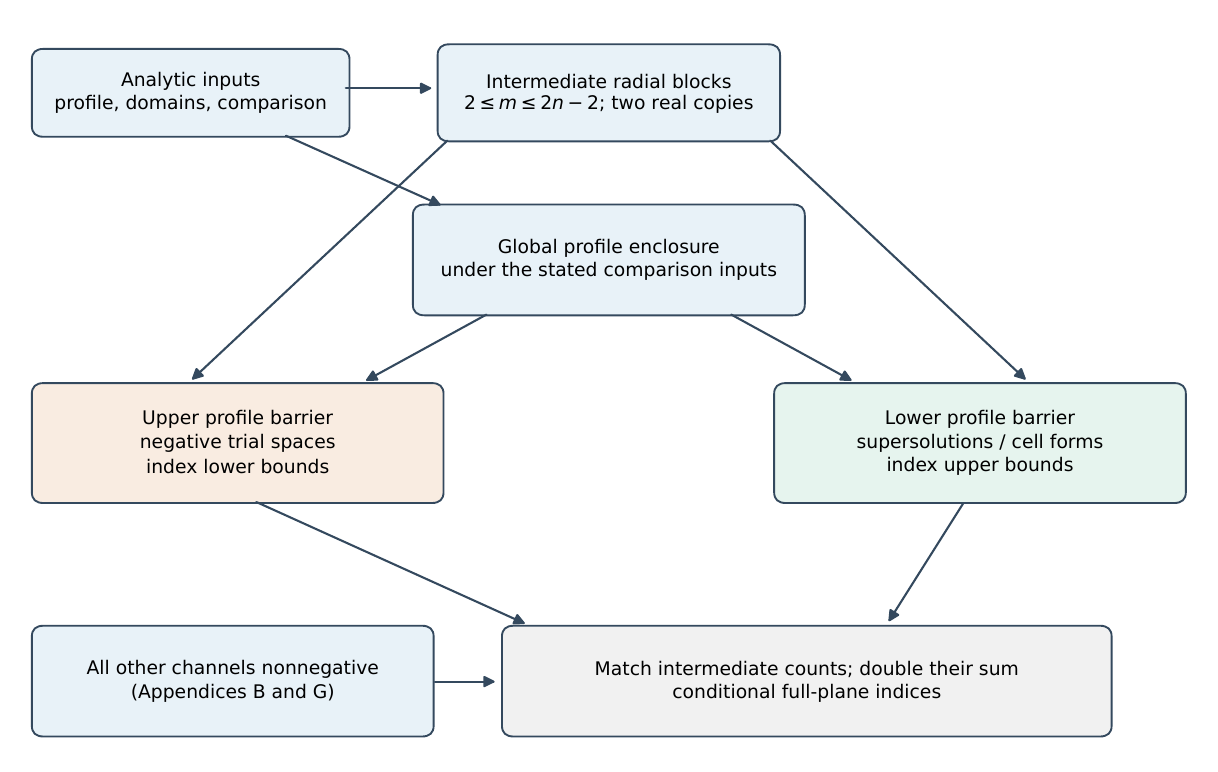}
\caption{Illustration of the proof dependencies, based on the channel decomposition and variational bounds in Appendices~\ref{sec:dependencies}--\ref{sec:hd-upper}. The finite checks and the analytic inputs play different roles: the diagram summarizes the conditional argument, not an end-to-end formal verification.}
\label{fig:pipeline}
\end{figure}

The calculation has two linked jobs, shown in Figure~\ref{fig:pipeline}. First, we enclose the unknown vortex profile between explicit lower and upper barriers whose residual signs and ordering at infinity are checked exactly. Second, we use the correct side of that enclosure in each variational estimate: negative trial spaces against the upper profile bound certify lower bounds on the index, while supersolutions or coupled cell forms against the lower profile bound certify upper bounds. Matching counts in every intermediate angular channel fixes the index; the general ground-state identities treat the remaining channels.

For degree four the upper count reduces, after an exact square completion, to scalar supersolutions separated by trace points; for degrees five through eight it uses coupled two-component cell estimates and interval-enclosed pivot inertia. Exact rational arithmetic is reconstructed by a separately written FLINT verifier. Lean checks selected algebra and finite components, but the PDE hypotheses and variational bridge are not formalized end to end. Thus the finite certificates are exact, while the passage to the full-plane conclusions remains conditional on the analytic inputs explicitly stated in the appendices.

\appendix
\section{Model, profile, and operator}\label{app:model}

\begin{figure}[ht]
\centering
\includegraphics[width=.88\linewidth]{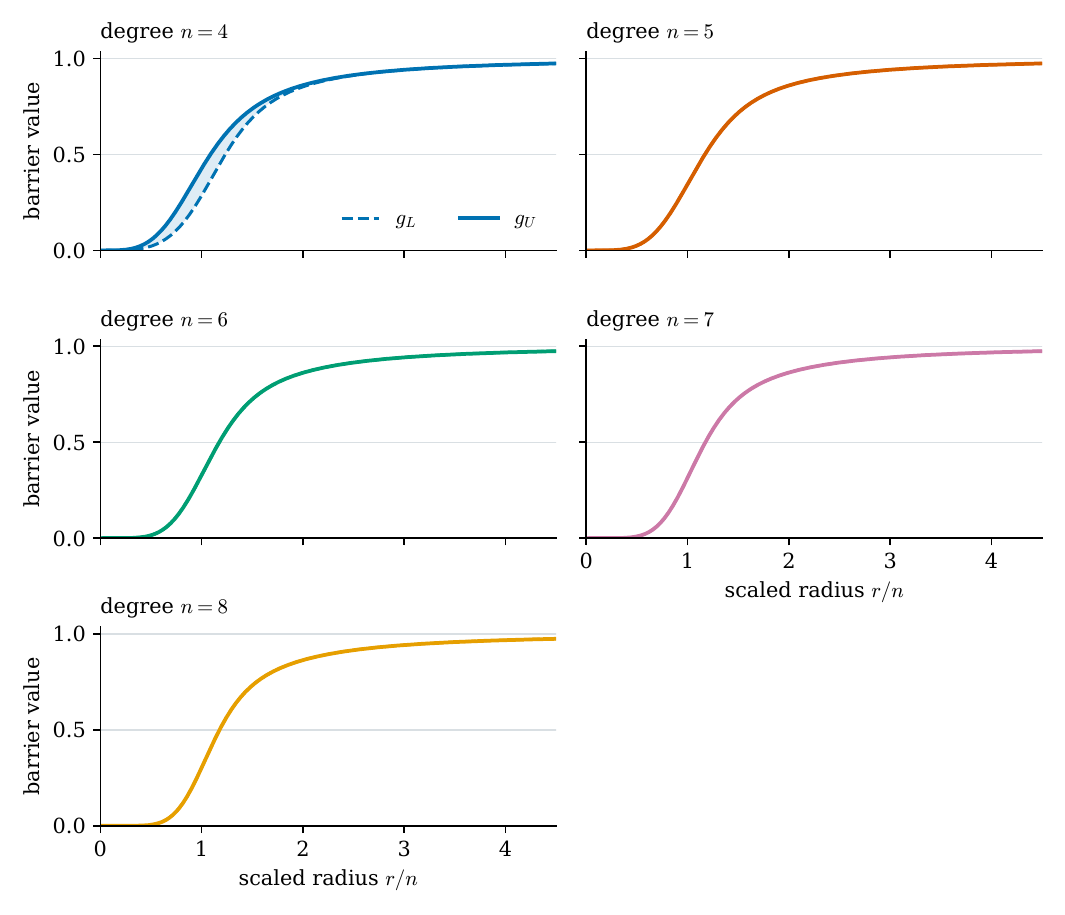}
\caption{Illustration of the exact lower and upper radial barriers, not sampled profile values. For $n=4$ they are given by Eqs.~\eqref{eq:barriers} (Appendix~\ref{sec:barriers}); for $n=5,\ldots,8$ their rational polynomial inputs are \texttt{degrees5-8/profiles/profile\_n5.json} through \texttt{profile\_n8.json} in the archived supplement (Appendix~\ref{sec:hd-barriers}, DOI: 10.5281/zenodo.24326105). The standard profile lies between the displayed barriers under the stated comparison hypotheses; the curves themselves are visual renderings, not certificate checks.}
\label{fig:profiles}
\end{figure}

We consider the equation without magnetic field
\begin{equation}\label{eq:pde}
-\Delta u=(1-|u|^2)u\quad\text{in }\R^2,
\end{equation}
and its standard degree-$n$ vortex $u_n(r,\theta)=f_n(r)e^{in\theta}$. The positive, increasing profile solves
\begin{equation}\label{eq:profile}
f_n''+r^{-1}f_n'-n^2r^{-2}f_n+(1-f_n^2)f_n=0,
\qquad f_n(0)=0,\quad f_n(\infty)=1.
\end{equation}
Figure~\ref{fig:profiles} shows the lower and upper barriers used to enclose the standard profile under the stated comparison hypotheses. The curves illustrate the barriers; they are not certificate checks.
The real-linear self-adjoint linearization is
\begin{equation}\label{eq:lin}
\mathcal L_n v=-\Delta v-(1-f_n^2)v+2u_n\operatorname{Re}(\overline{u_n}v).
\end{equation}
We use its real quadratic form on $H^1(\R^2;\C)$ and its Friedrichs realization on real $L^2$. The Morse index is the maximal dimension of a strictly negative subspace; equivalently here it counts negative eigenvalues with real multiplicity. Nondegeneracy means that the bounded entire $C^2$ kernel contains only the three symmetry fields $iu_n$, $\partial_{x_1}u_n$ and $\partial_{x_2}u_n$. These are not $L^2$: the phase field has nonzero limiting modulus and translations decay as $r^{-1}$.
\section{Degree four: channels and analytic dependencies}\label{sec:dependencies}
For $m\ge1$ the angular decomposition has two isomorphic real copies of
\begin{multline}\label{eq:block}
Q_m^{(n)}[a,b]=\int_0^\infty\bigg\{a'^2+b'^2+
\left(\frac{(n-m)^2}{r^2}+2f_n^2-1\right)a^2\\
+\left(\frac{(n+m)^2}{r^2}+2f_n^2-1\right)b^2+2f_n^2ab\bigg\}r\dd r.
\end{multline}
We omit $n=4$ from the notation below. The radial form domain is the closure of the corresponding smooth entire-plane Fourier fields in the form norm. Kernel solutions are regular at zero; the indicial exponents are $|n-m|$ and $n+m$, with the logarithmic branch excluded when $m=n$. Trial functions need only belong to the form domain, not have the exact indicial exponents of solutions.

We use the following general-$n$ ingredients from version 1 of~\cite{DPLMWY2026}, which is an \emph{unrefereed preprint}. All statement and equation numbers in this list refer to that work.
\begin{enumerate}
\item The essential spectrum of every $m\ge1$ block is $[0,\infty)$, the negative spectrum is finite, and
$\nu(Q_m)=\ind Q_m+\dim\ker_{L^2}Q_m$ (Lemma~2.1, equation~(2.2)). Here $\nu$ is the maximal nonpositive-subspace dimension.
\item Bounded regular zero modes for $m\ge2$ lie in radial $L^2(r\dd r)$ and in the form domain (origin and infinity estimates~(2.3)--(2.4), Section~2, pp.~7--8). The massive and phase variables are $A=a+b$ and $P=a-b$, respectively. The decaying phase branch is $O(r^{-m})$, which is square-integrable precisely for $m>1$.
\item The $m=0$ block is nonnegative with bounded kernel generated by phase (Section~3, equation~(3.1) and the unnumbered $Q_0^\pm$ display). The $m=1$ blocks are nonnegative with bounded kernel generated by translations (ground-state identity~(3.6)). Blocks $m\ge2n-1$ are strictly positive (comparison~(3.7)); this is strict form positivity, not a uniform gap above the essential spectrum.
\item The barrier ratio comparison (Lemma~2.2), profile monotonicity of forms (equations~(3.8)--(3.9)), scalar reduction (Lemma~3.1, equation~(3.12)) and trace-point bound (Proposition~3.2) apply at general degree.
\end{enumerate}
Consequently only $m=2,3,4,5,6$ require new work. For clarity, at the endpoint $m=7$ the comparison with $Q_1$ has coefficients $(m-1)(m-7)$ and $(m-1)(m+9)$ multiplying $a^2/r^2$ and $b^2/r^2$. Equality in the nonnegative comparison is incompatible with the nonzero second component of the translation ground state.

The classical profile properties follow from~\cite{BergerChen1989,ChenElliottQi1994,HerveHerve1994}. The regular-origin expansion from these references and the expansion at infinity proved in Lemma~\ref{lem:hd-remainder} give
\begin{equation}\label{eq:asym}
\begin{aligned}
f_4(r)&=\kappa_4r^4(1+O(r^2))&& (r\to0),\\
f_4(r)&=1-8r^{-2}-48r^{-4}-896r^{-6}+O(r^{-8})&& (r\to\infty).
\end{aligned}
\end{equation}
The remainder follows by a maximum-principle comparison, not merely formal series recursion or numerical shooting.

\section{Degree four: global barriers for the profile}\label{sec:barriers}
\begin{figure}[htbp]
\centering
\includegraphics[width=.85\linewidth]{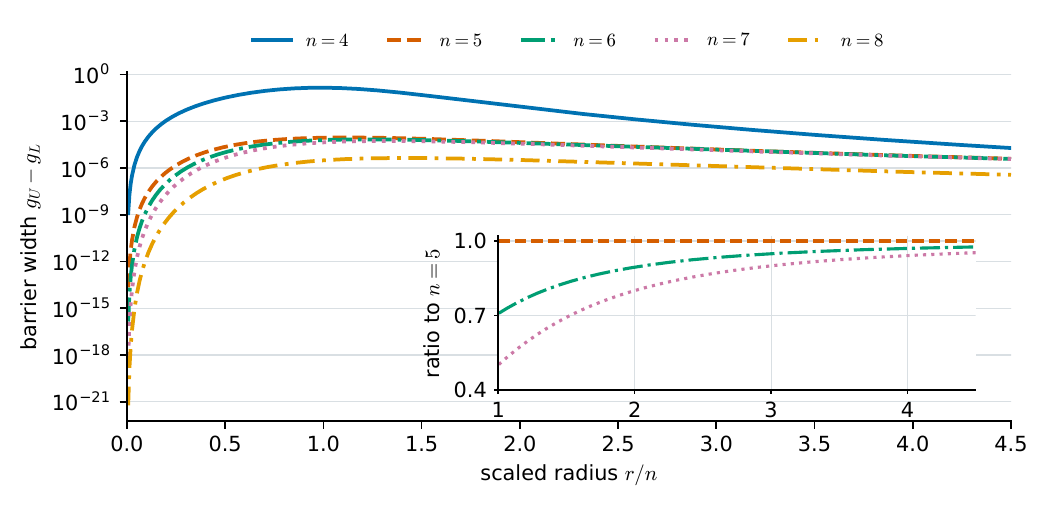}
\caption{Illustration of the width $g_U-g_L$ between the profile barriers in Figure~\ref{fig:profiles}, evaluated from the same formulas and archived inputs cited there. The logarithmic scale makes narrow enclosures visible; the displayed samples are not certificate checks or measurements of the profile. Under the comparison hypotheses, the barriers enclose the profile. The inset divides the widths for $n=6,7$ by the width for $n=5$ at the same scaled radius.}
\label{fig:gap}
\end{figure}

Put $x=r^2$ and define
\begin{align}
D_U&=x^4+16x^3+288x^2+6128x+55000,\label{eq:DU}\\
D_L&=x^4+16x^3+288x^2+6160x+500000,\label{eq:DL}\\
g_U^2&=x^4/D_U,\qquad g_L^2=x^4/D_L.\label{eq:barriers}
\end{align}
Both denominators are positive for $x\ge0$. For $g=x^2D^{-1/2}$ and $E_4(g)=g''+r^{-1}g'-16r^{-2}g+(1-g^2)g$, direct differentiation gives
\begin{equation}\label{eq:residual}
\frac{D^2E_4(g)}g=D^2-x^4D-2xDD''+3x(D')^2-10DD'.
\end{equation}
The two residual polynomials are
\begin{align*}
b_U={}&-16x^5-110600x^4-2559232x^3-6554624x^2\\
&\hspace{12mm}+31053312x-345400000,\\
b_L={}&16x^5+333824x^4-16798208x^3-49084160x^2\\
&\hspace{12mm}+2438380800x+219200000000.
\end{align*}
The exact certificate establishes $-b_U>0$ and $b_L>0$ on $[0,\infty)$. By~\eqref{eq:asym},
\begin{equation}\label{eq:Df}
x^4/f_4^2=x^4+16x^3+288x^2+6144x+O(1).
\end{equation}
Thus $f_4<g_U$ and $f_4>g_L$ for large $r$. The coefficients 6128 and 6160 straddle 6144; no unproved coefficient of $r^{-8}$ is needed.
Figure~\ref{fig:gap} shows how the barrier width varies with $r/n$ at degrees four through eight.

\begin{lemma}[Computer-assisted]\label{lem:barrier}
For every $r>0$, $g_L(r)<f_4(r)<g_U(r)$. Moreover $A_m=(4+m)^2-x(1-g_L^2)>0$ for every $m\ge2$.
\end{lemma}
\begin{proof}
Apply the ratio comparison with the residual signs and the ordering at infinity. The origin constants of $f_4$ and $g$ need not coincide: for $z=f_4/g$,
\[
(rg^2z')'=rg^2z\left[g^2(z^2-1)-E_4(g)/g\right],
\]
and $z$ has a finite positive limit with $rg^2z'\to0$ at zero. On $\{z>1\}$ for the upper barrier, the right side is strictly positive, preventing return to the known ordering at infinity; reverse the inequalities for the lower barrier. Finally the certificate proves
\[
D_LA_2=20x^4+288x^3+4208x^2-278240x+18000000>0
\]
on $[0,\infty)$, and $A_m\ge A_2$ for $m\ge2$.
\end{proof}
In particular $500000^{-1/2}\le\kappa_4\le55000^{-1/2}$. This is a certified enclosure. Double-precision shooting gives the numerical approximation $\kappa_4\simeq0.003327173400679$; its shooting bracket is not an error bound and these digits are not certified. Collocation near the origin is less accurate.

\section{Degree four: upper bounds by trace-separated supersolutions}\label{sec:upper}
Let $Q_{m,g}$ denote~\eqref{eq:block} with $f_4^2$ replaced by $g^2$. Since
\begin{equation}\label{eq:monotonicity}
Q_m-Q_{m,g}=2\int_0^\infty(f_4^2-g^2)(a^2+ab+b^2)r\dd r,
\end{equation}
$Q_m\ge Q_{m,g_L}$. For $t=\log r$, $x=e^{2t}$, set
\begin{equation}\label{eq:potential}
\begin{aligned}
P&=x(1-g_L^2),\qquad W=xg_L^2,\qquad A_m=(4+m)^2-P,\\
V_m&=(4-m)^2-P+\frac{A_mW}{A_m+W}.
\end{aligned}
\end{equation}
Writing $a=-d$, $b=c$ yields the exact square completion
\begin{multline}\label{eq:square}
Q_{m,g_L}=\int_{\R}\bigg\{\dot d^2+V_md^2+\dot c^2\\
+(A_m+W)\left(c-\frac{Wd}{A_m+W}\right)^2\bigg\}\dd t
\ \ge\ \ell_m[d]:=\int_{\R}(\dot d^2+V_md^2)\dd t.
\end{multline}
The rational denominators are positive by Lemma~\ref{lem:barrier}. In code,
\begin{align*}
E_m&=(4+m)^2D_L-xD_L+2x^5=D_L(A_m+W),\\
V_{\rm num}&=(4-m)^2D_LE_m-x(D_L-x^4)E_m+(D_LA_m)x^5,
\end{align*}
so $V_m=V_{\rm num}/(D_LE_m)$; the identities and denominator signs are checked exactly.

\begin{proposition}\label{prop:trace}
If the complement of $K$ points in $\R$ has a positive strict supersolution of $-\partial_t^2+V_m$ on each component, then $\nu(Q_m)\le K$.
\end{proposition}
\begin{proof}
This is Proposition~3.2 of~\cite{DPLMWY2026}. Its mechanism is worth recording. On each component, for compactly supported $\eta$,
\[
\int(\dot\eta^2+V_m\eta^2)\dd t
=\int h^2\left|\left(\eta/h\right)^{\boldsymbol\cdot}\right|^2\dd t
+\int\frac{-\ddot h+V_mh}{h}\eta^2\dd t.
\]
For energy-class $\eta$ vanishing at the trace points, approximation removes the finite endpoints. At a zero-potential infinite end, $\dot\eta\in L^2$ implies $\eta(t)^2/|t|\to0$, so cutoffs with transition length proportional to $|t|$ have vanishing error. This includes the $m=4$ origin end, where $\eta$ need not be $L^2(\dd t)$. The trace-zero scalar space is therefore strictly positive. On a nonpositive subspace of $Q_{m,g_L}$, projection $(c,d)\mapsto d$ is injective, since $Q_{m,g_L}[c,0]=\int(\dot c^2+(A_m+W)c^2)\dd t>0$ for $c\ne0$. More than $K$ dimensions would leave a nonzero vector satisfying all $K$ trace conditions, a contradiction. Monotonicity transfers the bound to $Q_m$.
\end{proof}

\subsection{Polynomial inner supersolutions}
No certified Bessel evaluation is needed. Define the rational polynomial
\begin{equation}\label{eq:trunc}
p_N^{(k)}(y)=\sum_{j=0}^N\frac{(-y/4)^j}{j!(j+k)!},\qquad
\mathcal B_kq=-xq-4(k+1)xq'-4x^2q''.
\end{equation}
For $k=|4-m|$, $h=\sigma x^{k/2}q(x)$ and $\Phi_m=W+A_mW/(A_m+W)>0$, differentiation gives
\begin{equation}\label{eq:inneridentity}
\frac{-\ddot h+V_mh}{h}=\Phi_m+\frac{\mathcal B_kq}{q}.
\end{equation}
The certificate verifies $\sigma q>0$ and $\sigma\mathcal B_kq/x^v>0$ on every closed interval in Table~\ref{tab:inner}, where $x^v$ is the largest common monomial factor of $\mathcal B_kq$. Thus $h>0$ and its residual is strict on the open component. The truncations are motivated by the Bessel series but are checked as finite polynomials, without a truncation-error estimate. In particular the trace points are rational $x$ endpoints, not asserted Bessel zeros.
\begin{table}[t]
\caption{Exact inner components; $q=p_N^{(k)}(\lambda x)$ and $c_0=144579/25000$. A trace point in $t$ is one half the logarithm of an interior $x$ endpoint.}\label{tab:inner}
\centering
\begin{tabular}{cccccc}
\toprule
$m$ & $k$ & $x$ interval & $\sigma$ & $N$ & $\lambda$\\
\midrule
2 &2&$(0,2637/100)$&1&25&1\\
3 &1&$(0,367/25)$&1&21&1\\
4 &0&$(0,c_0)$&1&15&1\\
4 &0&$(c_0,3047/100)$&$-1$&20&$100001/100000$\\
5 &1&$(0,367/25)$&1&21&1\\
6 &2&$(0,2637/100)$&1&25&1\\
\bottomrule
\end{tabular}
\end{table}
The small dilation in the second $m=4$ polynomial makes its sign strict at the shared rational endpoint; it is not a numerical approximation to an exact zero. The signs and residuals on both adjacent closed intervals are certified separately.

\subsection{Tail supersolutions}
On the last component $x>x_c$ take
\begin{equation}\label{eq:tail}
\begin{aligned}
h&=(x-x_{\rm lo})x^{-s}e^{-\beta/x},\\
q_t:=\dot h/h&=\frac{2x}{x-x_{\rm lo}}-2s+\frac{2\beta}{x},\\
\ddot h/h&=2x\partial_xq_t+q_t^2.
\end{aligned}
\end{equation}
For the exact parameters in Table~\ref{tab:tail}, $x_{\rm lo}<x_c$, and
\[
N_m=\left(V_m-\ddot h/h\right)x^2(x-x_{\rm lo})^2D_LE_m
\]
is a rational polynomial, positive on $[x_c,\infty)$ by the certificate. All multiplying factors are positive there. The inner and tail intervals tile $(0,\infty)$ with one interior endpoint for $m=2,3,5,6$ and two for $m=4$.
\begin{table}[t]
\caption{Exact tail parameters.}\label{tab:tail}
\centering
\begin{tabular}{ccccc}
\toprule
$m$&$x_c$&$x_{\rm lo}$&$s$&$\beta$\\
\midrule
2&$2637/100$&26&$7/4$&26\\
3&$367/25$&$1467/100$&$281/100$&$339/10$\\
4&$3047/100$&$152/5$&$14/5$&70\\
5&$367/25$&$73/5$&$13/4$&40\\
6&$2637/100$&26&2&30\\
\bottomrule
\end{tabular}
\end{table}
\begin{lemma}[Computer-assisted]\label{lem:upper}
For $m=2,\ldots,6$, $\nu(Q_m)\le K_m$, where
\[
(K_2,K_3,K_4,K_5,K_6)=(1,1,2,1,1).
\]
\end{lemma}
\begin{proof}
The exact certificates verify the symbolic identities, polynomial signs and interval tiling. Apply Proposition~\ref{prop:trace} with the displayed supersolutions.
\end{proof}

\section{Degree four: lower bounds by exact negative subspaces}\label{sec:lower}
To avoid validated numerical integration, the final certificates use a piecewise degree-12 rational polynomial $U$ on $[0,160]$. The pieces have breakpoints
\begin{equation}\label{eq:breaks}
0,1,2,4,8,16,32,64,112,160.
\end{equation}
Their coefficients are supplied in the supplement. On each piece $[x_i,x_{i+1}]$, the certificate proves
\begin{equation}\label{eq:majorant}
U_i(x)D_U(x)-x^4>0,
\end{equation}
hence $U_i>g_U^2>f_4^2$ in its interior. Adjacent polynomials need not agree at the endpoints; the piecewise function is measurable and endpoint values do not affect the forms.

All tests have $X=160$, $p=10$, $k=|4-m|$, and $j=k+2$. Here $j$ is the chosen origin exponent of the second trial component, not its angular degree $4+m$; in Appendices~\ref{sec:hd-lower}--\ref{sec:hd-upper}, $j$ instead denotes $n+m$. We set
\begin{equation}\label{eq:tests}
a=r^kA(x),\quad b=r^jB(x),\qquad
\begin{pmatrix}A\\B\end{pmatrix}
=(1-x/X)^2\sum_{i=0}^p\begin{pmatrix}\alpha_i\\\beta_i\end{pmatrix}P_i(2x/X-1)
\end{equation}
on $0\le x\le X$, extended by zero. Here $P_i$ is the Legendre polynomial. The saved numerical vectors define exact rational coefficients as follows: divide each vector by its maximum absolute entry, interpret the resulting stored binary64 values exactly as Python floats, and apply \texttt{Fraction.limit\_denominator(1000000)}. After this deterministic input conversion all certificate operations are rational; success does not rely on the vectors being true eigenvectors. This rule and the saved JSON fix the test functions reproducibly. The double cutoff makes their zero extensions $C^1$ at $\sqrt X$. The origin powers give finite kinetic and centrifugal energy, including $k=0$, so the tests lie in the form domain.

For one test, substitution $\dd x=2r\dd r$ gives
\begin{equation}\label{eq:lowerform}
Q_{m,U}[a,b]=\int_0^X H(x)\dd x+\sum_i\int_{x_i}^{x_{i+1}}U_i(x)T(x)\dd x,
\end{equation}
where
\begin{align*}
H={}&\tfrac12\bigl[x^{k-1}(kA+2xA')^2+k^2x^{k-1}A^2-x^kA^2\\
&\hspace{8mm}+x^{j-1}(jB+2xB')^2+(4+m)^2x^{j-1}B^2-x^jB^2\bigr],\\
T={}&x^kA^2+x^jB^2+x^{k+1}AB.
\end{align*}
For $k=0$, the first-component part of $H$ is $2x(A')^2-A^2/2$, a polynomial. Thus every integral is rational. Polarization gives the exact Gram matrix $M$ of the form for the two tests when $m=4$.

\begin{table}[t]
\caption{Calculated decimal displays of exact rational certificate quantities for $Q_{m,U}$. Signs are decided on the exact rationals, not on these rounded displays.}\label{tab:lower}
\centering
\begin{tabular}{clrr}
\toprule
$m$&quantity&value&required sign\\
\midrule
2&$Q[v]$&$-425.5362545$&$<0$\\
3&$Q[v]$&$-138.1067208$&$<0$\\
4&$M_{11}$&$-39.35183182$&$<0$\\
4&$\det M$&$14.13280473$&$>0$\\
5&$Q[v]$&$-135.6782330$&$<0$\\
6&$Q[v]$&$-259.6037026$&$<0$\\
\bottomrule
\end{tabular}
\end{table}
\begin{lemma}[Computer-assisted]\label{lem:lower}
For $m=2,\ldots,6$, $\ind Q_m\ge K_m$.
\end{lemma}
\begin{proof}
The exact integrals have the signs in Table~\ref{tab:lower}. For $m=4$, $M_{11}<0$ and $\det M>0$ establish negative definiteness of the full two-dimensional Gram matrix, not merely negativity of two individual vectors. Since $a^2+ab+b^2\ge0$, the majorant implies $Q_m\le Q_{m,U}$ on supported tests. These are therefore negative subspaces for the true profile as well. The variational principle gives the asserted index lower bounds.
\end{proof}

\section{Degree four: assembly of the theorem}\label{sec:assembly}
\begin{proof}[Proof of Theorem~\ref{thm:main}]
Lemmas~\ref{lem:upper} and~\ref{lem:lower} give, in each intermediate channel,
\[
K_m\le\ind Q_m\le\nu(Q_m)=\ind Q_m+\dim\ker_{L^2}Q_m\le K_m.
\]
Consequently equality holds and all five $L^2$ kernels vanish. A bounded regular zero mode in these channels is $L^2$ by the general-degree decay result, hence is zero. The phase, translation and high-channel results of Appendix~\ref{sec:dependencies} account for the other channels and yield~\eqref{eq:boundedkernel}. The phase field and every nonzero real translation combination fail to lie in $L^2$, so the $L^2$ kernel of the full operator is trivial. There are two real angular copies of every $m\ge1$ block. The other blocks have no negative directions, so the full real index is $2(1+1+2+1+1)=12$.
\end{proof}

\section{Degrees five to eight: analytic inputs}\label{sec:hd-inputs}
For $n\in\{5,6,7,8\}$, newly defined symbols are local to this part. Write $\E_n(f):=f''+r^{-1}f'-n^2r^{-2}f+(1-f^2)f$ for the profile operator, and $\mathcal Q_f(v)$ for the radial form~\eqref{eq:block} in $t=\log r$, with $n,m$ implicit. All source numbering below refers to arXiv:2608.04976v1~\cite{DPLMWY2026}. Its main Theorems~1.1--1.2 concern degrees two and three; the general-degree ingredients used here are the following explicit hypotheses.
\begin{enumerate}
\item The standard profile exists, is positive and strictly increasing on $(0,\infty)$, satisfies $0<f_n<1$, has regular origin $f_n=\kappa_n r^n(1+O(r^2))$, and tends to one at infinity~\cite{BergerChen1989,ChenElliottQi1994,HerveHerve1994}. Equations (1.1)--(1.2) of the cited preprint state the profile equation and asymptotics; the remainder used here is proved below.
\item The Fourier decomposition (2.1) gives two real copies of each channel
$m\geq1$, and the closed-form and variational framework of Lemma~2.1 and (2.2)
applies. Its essential spectrum starts at zero and its negative spectrum is finite.
The usual origin regularity, density and closure of compactly supported test
functions, and the tail trace/completion-of-square identities are assumed.
\item Lemma~2.2 is the ratio comparison: a positive regular-origin $g$ with
$g\to1$, $\E_n(g)\leq0$ and $f_n/g<1$ near infinity bounds $f_n$ from above;
the reversed inequalities give a lower bound. The ordering at infinity is an
actual hypothesis, verified in Appendix~\ref{sec:hd-barriers}, not omitted.
\item The ground-state identities (3.1), (3.2)--(3.6), and comparison (3.7)
apply on the closed form domain. Their algebra and positivity arguments are
general in $n$, as checked next; they are not extrapolated degree-two numerics.
\end{enumerate}
The classical profile theory cited there includes Herv\'e--Herv\'e~\cite{HerveHerve1994}.

For clarity, the degree-independent low/high-mode argument is short.
The phase form has the representation
\[
 Q_0^-[b]=\int_0^\infty f_n^2\bigl|(b/f_n)'\bigr|^2r\,dr\geq0,
 \quad Q_0^+[a]=Q_0^-[a]+2\int_0^\infty f_n^2a^2r\,dr\geq0.
\]
Set $q=f_n'+nf_n/r>0$ and $p=nf_n/r-f_n'$. To see $p>0$, put
$z=rf_n'/f_n$ and $t=\log r$. The profile equation gives
$\dot z=n^2-r^2(1-f_n^2)-z^2$ and the origin expansion gives
$z=n-r^2/(2(n+1))+O(r^4)<n$ initially. A first contact with $n$ would have
$\dot z=-r^2(1-f_n^2)<0$, a contradiction. Differentiating the vortex gives
the positive pair $(q,p)$ solving (3.4)--(3.5), and expansion of squares gives
\begin{equation}\label{eq:hd-gs}
 Q_1[a,-c]=\int_0^\infty\left\{
 q^2|(a/q)'|^2+p^2|(c/p)'|^2+
 f_n^2pq(a/q-c/p)^2\right\}r\,dr\geq0.
\end{equation}
Lastly,
\begin{equation}\label{eq:hd-high}
 Q_m-Q_1=\int_0^\infty\left\{
 (m-1)(m-2n+1)a^2+(m-1)(m+2n+1)b^2\right\}\frac{dr}{r}.
\end{equation}
It is nonnegative for $m\geq2n-1$, including the endpoint. Nonnegativity,
not a strict gap or kernel statement, is all we need. Thus only
$2\leq m\leq2n-2$ must be certified; this range grows with $n$.

\section{Degrees five to eight: global exact profile barriers}\label{sec:hd-barriers}
Write $s=n^2$, $x=r^2$, $y=x/(s+x)$, and
$g=y^{n/2}H(y)$ for a rational polynomial $H$. The stored polynomials satisfy
$H(1)=1$ and $H'(1)=-(n-1)/2$. Direct differentiation gives
\begin{align}
 s\E_n(g)/y^{n/2}&=R(H),\label{eq:hd-residual}\\
 R(H)&=sH(1-y^nH^2)+(1-y)\bigl[-n(2(n+1)-(n+2)y)H\notag\\
 &\hspace{12mm}+4(1-y)((n+1)-(n+2)y)H'+4y(1-y)^2H''\bigr].\notag
\end{align}
The finite checks prove positivity on $[0,1]$ of $H$, $nH+2yH'$,
$R(H_L)/(1-y)^2$, $-R(H_U)/(1-y)^2$, and
$(H_U-H_L)/(1-y)^2$. The quotient identities are checked exactly.
Bernstein positivity is established by exact midpoint de Casteljau subdivision:
strictly positive coefficients imply positivity; an unresolved subdivision is
rejected, never accepted numerically. In particular both barriers are regular
and positive at the origin and monotone.

\begin{lemma}[Remainder and ordering at infinity]\label{lem:hd-remainder}
Let $n$ be a fixed positive integer, $s=n^2$, and let $f_n\in C^2((0,\infty))$ solve \eqref{eq:profile} with $f_n(r)\to1$ as $r\to\infty$. Then there exist $R,C>0$, depending on $n$ and $f_n$, such that
\[
 \left|f_n(r)-1+\frac{s}{2r^2}+\frac{s(s+8)}{8r^4}
 +\frac{s(s^2+32s+128)}{16r^6}\right|\le Cr^{-8}
 \qquad(r\ge R).
\]
This proves the expansion at infinity stated in~\cite[equation~(1.2)]{DPLMWY2026}. For degrees five through eight, the certified barriers have the following further ordering.
For either normalized polynomial barrier put
$c_g=s^2(H''(1)+(5-n^2)/4)$. Then
$g^2=1-sr^{-2}+c_gr^{-4}+O(r^{-6})$.
The certificate residuals imply $c_{g_L}<-2s<c_{g_U}$, hence
$g_L<f_n<g_U$ near infinity and, by the ratio comparison, globally.
\end{lemma}
\begin{proof}
Let $F=1+ar^{-2}+br^{-4}+dr^{-6}$, with
$a=-s/2$, $b=-s(s+8)/8$ and $d=-s(s^2+32s+128)/16$.
Write $z=r^{-2}$. Direct substitution gives
\[
 \E_n(F)=4z^3F_{zz}+4z^2F_z-szF+(1-F^2)F.
\]
The coefficients of $z$, $z^2$ and $z^3$ are, respectively,
$-s-2a$, $4a-sa-2b-3a^2$, and
$16b-sb-2d-6ab-a^3$; the displayed choices make all three zero.
The constant coefficient is also zero. Thus
$\E_n(F)=\sum_{j=4}^{9}e_jr^{-2j}$ for real constants $e_j$.
Exact subtraction, using $f_n^3-F^3=(f_n-F)(f_n^2+f_nF+F^2)$, gives
\[
 (-\partial_r^2-r^{-1}\partial_r+c(r))w=\E_n(F),\quad
 w=f_n-F,\quad c=s/r^2+f_n^2+f_nF+F^2-1.
\]
Since both $f_n$ and $F$ tend to one, $c\to2$. Choose $R_0\ge1$
so that $c(r)\ge1$ for all $r\ge R_0$, and set
$R=\max\{R_0,\sqrt{128}\}$. Define
$K=\sum_{j=4}^{9}|e_j|R^{8-2j}$; then
$|\E_n(F)(r)|\le Kr^{-8}$ for every $r\ge R$.
Choose $C=\max\{1,2K,|w(R)|R^8\}$ and $h=Cr^{-8}$.
As $h'=-8Cr^{-9}$ and $h''=72Cr^{-10}$,
\[
 (-\partial_r^2-r^{-1}\partial_r+c)h
 =C(c-64/r^2)r^{-8}\ge \tfrac12 Cr^{-8}\ge Kr^{-8}.
\]
Here $64/R^2\le1/2$ is exactly the reason for $R^2\ge128$.
Both $w-h$ and $-w-h$ are nonpositive at $R$, tend to zero at infinity,
and have nonpositive image under $-\partial_r^2-r^{-1}\partial_r+c$.
If either were positive somewhere, it would attain a positive maximum at
a finite interior point. There its first derivative vanishes and its
second derivative is nonpositive, so the image is strictly positive
because $c\ge1$, a contradiction. Hence $|w(r)|\le Cr^{-8}$ for all
$r\ge R$. This proves the claimed remainder for each fixed positive integer
$n$; it supplies no estimate uniform in $n$ and no small-radius error bound.
It follows that $f_n^2=1-sr^{-2}-2sr^{-4}+O(r^{-6})$.
Taylor expansion of the explicit barrier gives the stated $c_g$.
If $\mathrm{red}$ is its signed positive residual quotient, exact algebra gives
\[
 s\,\mathrm{red}(1)=c_g+2s\quad\text{(upper)},\qquad
 s\,\mathrm{red}(1)=-(c_g+2s)\quad\text{(lower)}.
\]
The verifier checks these equalities and strict signs, so the coefficients
strictly straddle $-2s$. The asymptotic remainders then give the required
ordering. All remaining hypotheses of Lemma~2.2 of~\cite{DPLMWY2026} hold by the origin and residual
checks, giving the global conclusion. This argument does not mistake a formal
series for a remainder theorem.
\end{proof}

\section{Degrees five to eight: coupled channel sandwich and lower witnesses}\label{sec:hd-lower}
Put $t=\log r$, $x=e^{2t}$, $k=|n-m|$, $j=n+m$. Each radial form is
\begin{equation}\label{eq:hd-channel}
\begin{gathered}
 \mathcal Q_f(v)=\int_{\R}\bigl(|v_t|^2+v^TB_fv\bigr)dt,\\
 B_f=\begin{pmatrix}k^2&0\\0&j^2\end{pmatrix}-xI+xf^2M,\quad
 M=\begin{pmatrix}2&1\\1&2\end{pmatrix}.
\end{gathered}
\end{equation}
Since $M$ has eigenvalues $1,3$, the profile enclosure implies
$\mathcal Q_{g_L}\leq \mathcal Q_f\leq \mathcal Q_{g_U}$. The lower-index witness must therefore use
$g_U$, and the upper-index witness must use $g_L$. Each verifier function
reconstructs and enforces the required residual sign internally.

The cells are specified by exact $x$ endpoints $a<b$. Their $t$ length is
$\ell=\operatorname{atanh}z$, $z=(b-a)/(b+a)$, enclosed by
\[
 z+z^3/3+z^5/5\ \leq\ell\leq\
 z+z^3/3+z^5/5+\frac{z^7}{7(1-z^2)}.
\]
The endpoints are rounded outward to denominator $10^{15}$, giving
$\ell_-\leq\ell\leq\ell_+$. Monotonicity gives the constant matrix upper bound
$B_{g_U}\leq\operatorname{diag}(k^2,j^2)-aI+bg_U(b)^2M=:B_+$.
For the linear interpolant, kinetic energy is bounded above with $1/\ell_-$.
Potential integration uses $\ell_+$, with the diagonal correction
$(\ell_+-\ell_-)\|B_+\|/\ell_+$ to handle a possibly indefinite matrix.
The hat-function diagonal/off-diagonal weights are $1/3,1/6$.
Rounding each cell entry to denominator $10^{12}$ and adding $4/10^{12}$
to the diagonal gives a Loewner upper bound by the row-sum error bound.

The right endpoint of every trial vector is zero. At the left endpoint $x_0$,
extend the components as $(x/x_0)^{k/2}$ and $(x/x_0)^{j/2}$ times their nodal
values. Their angular/kinetic energies are $k,j$. Dropping the negative term
and using $M\leq3I$ bounds the remaining origin energy by the diagonal terms
$3x_0g_U(x_0)^2/[2(k+1)]$ and $3x_0g_U(x_0)^2/[2(j+1)]$.
Thus these are admissible compactly supported trial functions, including $k=0$.
Nodal values have denominator $10^7$; after multiplication by $10^{26}$ their
upper Gram matrix is integral. Reconstructing all entries and verifying strictly
alternating signs of its leading minors proves a negative subspace of dimension
$K_m$. No floating eigenvector or eigenvalue is trusted after rationalization.

\section{Degrees five to eight: upper-index witnesses on the full half-line}\label{sec:hd-upper}
\subsection{Origin and exterior Robin terms}
For $x\leq x_0\leq1$ discard the positive profile matrix. For scalar angular
degree $q\geq0$ use $h=x^{q/2}\exp[-x/(2(q+1))]$. Then
\[
 (q^2-x)-h_{tt}/h=x-x^2/(q+1)^2\geq0,
 \qquad h_t/h=q-x/(q+1).
\]
The ground-state identity gives the origin lower boundary penalty
$(q-x_0/(q+1))|v(t_0)|^2$. At $q=0$ this is negative, as retained by the
verifier; regularity makes the left boundary term vanish.

For $x\geq X$ choose $L\geq0$. The verifier checks $B_{g_L}-L^2I>0$ using
polynomials in $y$. Specifically, with $W=s y^{n+1}H_L^2$,
\[
 A=(k^2-L^2)(1-y)-sy+2W,\quad
 C=(j^2-L^2)(1-y)-sy+2W,
\]
positivity of $A$ and $(AC-W^2)/(1-y)$ on $[X/(s+X),1]$ proves it.
For compactly supported test functions, and then by the assumed form closure,
\begin{equation}\label{eq:hd-robin}
 \int_{t_X}^{\infty}(|v'|^2+v^TB_{g_L}v)dt
 \geq L|v(t_X)|^2+\int_{t_X}^{\infty}|v'+Lv|^2dt
 \geq L|v(t_X)|^2.
\end{equation}
We choose $L=\lfloor m/2\rfloor$ for convenience, not by a sharpness principle.
Any nonnegative $L$ passing the exact tests is permissible. In particular this
is not an unproved Dirichlet condition at a finite radius.

\subsection{Chord, bubble and length bounds}
On a cell write $v=\Lambda+z$, with $\Lambda$ the endpoint interpolant and
$z$ zero at both endpoints. The derivative cross term vanishes. If $D\leq B_{g_L}$
and $\|D\|\leq C$, Poincar\'e with $\pi^2>9$ and Young's inequality give
\begin{equation}\label{eq:hd-bubble}
 \mathcal Q_D(\Lambda+z)\geq
 \int|\Lambda'|^2+\int\Lambda^TD\Lambda
 -\eta\int|\Lambda|^2,\qquad
 \eta\geq\frac{C^2\ell_+^2}{9-C\ell_+^2},
\end{equation}
provided $9-C\ell_+^2>0$. This follows by minimizing
$(9/\ell_+^2-C)\|z\|_2^2-2C\|\Lambda\|_2\|z\|_2$.

Set $G=y^nH_L^2$. Differentiation gives
\[
 (xG)_{tt}=4xZ,\quad
 Z=G+y(1-y)(3-2y)G'+y^2(1-y)^2G''.
\]
The exact tests $10\pm Z>0$ imply $\|B_{g_L}''\|\leq124b$.
Its chord minus $\delta I$, $\delta=31b\ell_+^2/2$, is a pointwise lower
bound by the second-derivative interpolation estimate. Rounding $xG$ downward
at endpoints only lowers this chord, since $M\geq0$.
Take $C$ to be the maximum endpoint row-sum norm plus $\delta$.
Integrating the chord against hat functions gives endpoint weights
$(1/4,1/12)$ and cross weights $(1/12,1/12)$.
Subtracting $\delta+\eta$ uses weights $1/3,1/6$.
Use $1/\ell_+$ for kinetic energy and subtract the outward length correction
$(\ell_+-\ell_-)(C+\eta)/\ell_+$ from the potential diagonal.
This gives a fully rational lower cell form for arbitrary functions, not only
for trial interpolants.

\subsection{Finite inertia and the variational bridge}
Assemble the symmetric $2\times2$ block tridiagonal matrix $A$ including the
origin and exterior penalties. Its Schur pivots satisfy
$P_0=A_{00}$, $P_i=A_{ii}-A_{i,i-1}P_{i-1}^{-1}A_{i-1,i}$.
The certificate gives outward rational intervals for the three entries of each
pivot. The independent verifier reconstructs every cell and recurrence, checks
each enclosure and proves a nonzero determinant interval. For a symmetric
$2\times2$ pivot, negative determinant means one negative eigenvalue; positive
determinant and negative first diagonal means two; positive determinant and
positive first diagonal means zero. Congruence adds these counts to give
$\ind(A)=c_m$.

The cell, origin and tail inequalities prove $\mathcal Q_f(v)\geq T(v)^TA T(v)$,
where $T$ evaluates nodal values. Any strictly negative subspace injects under
$T$, since a vector with zero nodes cannot be negative. Its image is a negative
subspace for $A$, so $\ind(\mathcal Q_f)\leq c_m$. The lower Gram witnesses give
$K_m\leq\ind(\mathcal Q_f)$. The retained certificates give $K_m=c_m$ termwise as in
Figure~\ref{fig:indices}~(bottom). Summing and doubling, using \eqref{eq:hd-gs}--\eqref{eq:hd-high},
proves Theorem~\ref{thm:high} under its stated hypotheses.
This counts negative directions without classifying a zero resonance or
proving a positive full-plane gap.

\section{Computer-assisted proof and formal scope}\label{sec:computer}
\paragraph{Use of AI in the research workflow.} Under the author's direction and review, language-model agents generated the written proofs, designed and implemented the finite certificates and their verifiers, produced Lean sources, and performed computational checks. The primary degree-four implementation and the separately written FLINT verifier check the same saved trial data and mathematical constants using different code. They do not establish independent human derivation or verification. The degree-five-through-eight proof uses the exact FLINT reconstruction described below, not agreement between models, numerical diagnostics, or unverified Lean files. The paper states the analytic hypotheses and gives the arguments connecting the finite checks to the full-plane results. The AI disclosure in the Acknowledgements records the tools, scope of the author's review, and its limits.
\subsection{Degree four}
The exact certificates verify denominator positivity and both profile residual signs. They check the scalar identities, inner supersolution signs and tail numerator signs, together with exact interval tiling in all five channels. They also establish the majorant on all nine pieces and negative definiteness of the trial subspaces by exact form integration.

Polynomial positivity is checked by rational Bernstein subdivision and SymPy Sturm root counting. On $[a,\infty)$ the substitution $x=a+z/(1-z)$ and multiplication by $(1-z)^d$ give a polynomial on $[0,1]$; its endpoint $z=1$ accounts for the leading coefficient. Strictly positive Bernstein coefficients imply positivity because the basis is nonnegative and sums to one. Each assertion also has zero Sturm root count and a positive rational sample.

A separately written FLINT implementation reconstructs the polynomial certificates and lower-form integrals with rational arithmetic. It shares the saved trial data and stated mathematical constants, but imports neither the primary verifier nor SymPy. This is code independence, not independent mathematical derivation. Floating-point vectors specify rational trial functions by the conversion rule in Appendix~\ref{sec:lower}; their numerical accuracy is not assumed in any sign test.

\subsection{Degrees five to eight}
The exact verifier reconstructs the profile polynomials, cell matrices, Gram determinants and interval pivot recurrences with FLINT rational arithmetic. It checks positivity by exact de Casteljau subdivision. Expected indices, complete channel sets and termwise matching are enforced, as is the required barrier side. The same implementation rejects 20 data-tamper adversaries and 26 semantic adversaries. These include wrong-side Gram matrices recomputed consistently, unjustified Robin penalties and dependent trial vectors. They also test stale cell geometry, mismatched paired counts and barrier shifts with re-derived residuals.

High-precision quadrature and finite-element condensation agree with both cell inequalities at three sampled cells for $n=7$, $m=6$. This is a numerical check, not a proof input. Log-radius finite elements and physical-radius finite volumes also support the index counts under refinement. In particular, a near-threshold finite-box level at degree seven does not certify a positive planar spectral gap.

\subsection{Formal verification}
The Lean~4 project for degrees five through eight contains 97 source files: 93 generated modules, three supporting modules, and the import-only root \texttt{GLDegrees.lean}. The bounded consolidation replay succeeded for 15 of the 23 files it attempted. An earlier campaign on matching sources successfully checked those same 23 files, failed on one other file, and did not attempt the other 73, including the root. These are file counts, not a measure of theorem coverage. In the bounded replay, \texttt{GLDegrees.Tail5M2} exceeded the 5000~MB kernel allowance and succeeded on retry at 10000~MB; no other file was retried at that allowance in this replay. The shipped higher-degree configuration sets the allowance to 10000~MB; the replay command is given in the Data and code availability section below.

At degree four, Lean checks forty real polynomial positivity statements covering the profile barriers, scalar denominators, supersolutions and lower-form majorants. It also checks exact rational Gram signs, the central determinant, the two-by-two negative-definiteness criterion, square completion and monotonicity algebra. From explicitly supplied analytic hypotheses, it derives the channel counts, conditional kernel conclusions and doubled index~$12$.

For degrees five through eight, the bounded replay checks finite degree-five profile and tail identities and signs (the tail only for $m=2$), finite inertia counts for the saved degree-five pivot boxes, and signs of stored Gram minors and sums of stored channel counts at degrees five through eight. The remaining successful files supply definitions and supporting lemmas. These checks do not reconstruct the Gram entries from trial-function integrals or verify that the pivot boxes enclose the Schur recurrence. There is no recorded successful build of the higher-degree root, and no Lean theorem checks the full higher-degree certificate chain or derives the full-plane indices.

The degree-four Lean project states analytic hypotheses without proving them. The differential identification of certificate polynomials, trial-function admissibility and integration, and the trace, variational and Fourier-reconstruction arguments that link the certificates to the full-plane model are supplied outside Lean. The computational trust base includes exact integer and rational arithmetic, the polynomial libraries, and the interpreter and machine executing them.

\section*{Acknowledgements}
\subsection*{Author contributions}
D.R. conceived and directed the programme, selected and framed the problems, carried out research and analysis himself, orchestrated the research and the verification, wrote and edited the manuscript extensively, and reviewed all of the work, including the full manuscript and its arguments, in depth. He takes responsibility for the final work.
\subsection*{AI disclosure}\label{sec:llm}
Under his direction and review, LLM-based agents generated the mathematical proofs, computer-assisted certificates, computational implementations, Lean sources and manuscript drafts and edits, and carried out computational checks. For degree four, Anthropic Claude Opus~5.5 and Sonnet~5.5 were used; an OpenAI GPT-family model checked an earlier implementation, but its exact served identity was not recorded. OpenAI GPT-6.1-sol wrote the code-independent FLINT verifier and assisted with editing, and an OpenCode-hosted DeepSeek V4.1 Flash agent assisted with editing. For degrees five to eight, configured Claude Sonnet~5.5 agents generated the proofs, certificates and formalisation material; other AI agents reviewed the arguments. The computational checks and AI review described here do not constitute independent human proof review. These model names are configuration labels, not observed serving-model identities; the serving provider was not independently recorded for every interaction. Model agreement is not a proof. No claim is made that the author independently rederived every proof or certificate. No LLM is an author.
\subsection*{Funding}
No external grant was received for this work.
\subsection*{Competing interests}
The author declares no competing interests. No material measurement or commercial performance claim is made by this mathematical result.

\section*{Data and code availability}
The data that support the findings of this study are openly available at the following DOI: \url{https://doi.org/10.5281/zenodo.24326105} \citep{Rens2026Certificates}. No experimental measurements or human-subject data were generated.

The supplement contains exact trial data and certificate verifiers, with partial Lean sources. From its root the pinned finite-certificate command is
\begin{verbatim}
uv run --python 3.13 --no-project \
  --with-requirements requirements.txt \
  python -B replay_all.py
\end{verbatim}
The bounded replay for \texttt{GLDegrees.Tail5M2} used the following command from the supplement's \texttt{degrees5-8/lean/} directory, after its dependencies had been built:
\begin{verbatim}
lake env lean -M 10000 -j 1 \
  -DmaxHeartbeats=0 -DmaxRecDepth=200000 \
  -o .lake/build/lib/lean/GLDegrees/Tail5M2.olean \
  GLDegrees/Tail5M2.lean
\end{verbatim}
The shipped higher-degree kernel allowance is \texttt{-M 10000}, matching the successful bounded-replay invocation for this file; the preceding run at \texttt{-M 5000} exceeded that allowance. This is a kernel allowance, not a measured peak-memory requirement. The portable Git-based Lean dependency configuration has not been tested in a clean clone. The recorded checks used prebuilt dependencies and did not establish a successful build of the higher-degree root.
The supplement documents the distinction between exact certificates, numerical diagnostics and formal scope. Floating-point witness rediscovery is not byte-reproducible; the proof uses the saved, exactly certified inputs.

The \href{https://doi.org/10.5281/zenodo.24326103}{earlier archived technical report} is available on Zenodo under CC~BY~4.0. The \href{https://github.com/davrens101/gl-vortex-morse-indices}{source repository} and archived software supplement provide the code, certificates, Lean sources and documentation under Apache-2.0. No private dataset or online inference service is needed once the stated dependencies are installed.
\bibliography{refs}
\end{document}